\documentclass[aps, twocolumn]{revtex4}
\usepackage{bm}
\usepackage{amsmath}
\usepackage{upgreek}
\usepackage{hyperref, cleveref}
\usepackage[english]{babel}
\usepackage[utf8]{inputenc}
\usepackage[colorinlistoftodos, color=green!40, prependcaption]{todonotes}
\begin{document}
\textcolor{blue}{Published version:} \textcolor{red}{J. Phys. G 51
(2024) no.9, 095203 doi:10.1088/1361-6471/ad63c0 }
\title{$p_{T}$-spectra, nuclear modification factors ( $R_{AA}$, and $R_{CP}$ ) of (multi-) strange hadrons in  Au+Au collisions at $\sqrt{s_{NN}}$ = 200 GeV with HYDJET++}
\author{Gauri Devi$^{1}$\footnote{gauri.devi13@bhu.ac.in}, Arpit Singh$^1$\footnote{arpit.singh@bhu.ac.in},  and  B. K. Singh$^{1}$\footnote{bksingh@bhu.ac.in, director@iiitdmj.ac.in(corresponding author)}$^{,2}$ }
 
\affiliation{$^{1}$ Department of Physics, Institute of Science, Banaras Hindu University (BHU), Varanasi 221005, India  \\ $^{2}$ Discipline of Natural Sciences, PDPM Indian Institute of Information Technology Design \& Manufacturing, Jabalpur 482005, India }


\begin{abstract}
In this article, we have reported the transverse momentum ($p_T$) spectra and nuclear modification factors of (multi-) strange hadrons produced in Au+Au collisions at $\sqrt{s_{NN}} =$ 200 GeV using the Monte Carlo HYDJET++ model. For the present study, we have tuned few of the input parameters, in both soft as well as hard parts, of the model to appropriately describe the production of (multi-) strange hadrons. We have presented the $p_T$-spectra of (multi-) strange hadrons in different centrality intervals. On comparing $p_T$-spectra with the experimental data, we observe that the model does not achieve thermal equilibrium for kaons toward peripheral collisions and for omega baryons for all the centrality intervals. The $R_{AA}$ results obtained by the model reproduce the experimental data well while the $R_{CP}$ results show less suppression at higher $p_T$ than the experimental data. Further, HYDJET++ results are also compared with different theoretical models and discussed, wherever possible. 
\end{abstract}
\maketitle

\section{Introduction}
\label{Introduction}
Investigation of properties of (multi-) strange particle produced in a relativistic high energy nucleus-nucleus collisions is an important tool for exploring the deconfined and chirally-symmetric medium of strongly interacting quarks and gluons termed as the Quark Gluon Plasma (QGP). 
In fact, an enhancement in the yield of strange hadrons in A+A collisions appropriately scaled by $N_{coll}$ compared to that in p+p collisions at the same energy serves as an important signal for the formation of QGP medium in A+A collisions~\cite{STAR:2007cqw}. Multi-strange hadrons (especially $\Xi$ and $\Omega$)~\cite{STAR:2006egk} have small hadronic cross-sections and an early hadronization compared to non-strange hadrons~\cite{Zhu:2015dfa, Cleymans:2004pp, Lokhtin:2015dka, Lokhtin:2016xnl, Waqas:2021bsy,Waqas:2021rmb, ToporPop:2007hb}, therefore, revealing valuable information about the partonic stage rather than the hadronic stage of the medium evolution.\\
Flavour creation ($gg \rightarrow s\overline{s}$, $q\overline{q}\rightarrow s\overline{s}$) and flavour excitation ($gs \rightarrow gs$, $qs \rightarrow qs$)~\cite{Blume:2011sb} are the dominant mechanism for strangeness creation during hard partonic scattering and gluon splitting ($g\rightarrow s\overline{s}$) during subsequent partonic evolution. High-$p_{T}$ strange hadrons are produced by this process while low-$p_T$ strange hadrons production is dominated by non-perturbative processes.\\
Prior to the formation of the QGP medium, parton (quark and gluon) scattering occurs early during hard collisions. These partons propagate through the medium and then fragment into collimated sprays of hadrons known as jets. The properties of these high-$p_{T}$ jets are modified because of medium effects which get reflected in the final state spectra of high-$p_{T}$ hadrons. Thus, the study of jets reveals the properties of the medium, i.e., its stopping power and transport coefficient, which they traverse before hadronization. The hard scattered partons are expected to strongly interact and lose energy either through interaction with medium partons or through gluon bremsstrahlung~\cite{Gyulassy:1993hr}. This phenomenon is known as jet quenching and results in a strong suppression of high-$p_{T}$ hadrons compared to p+p collisions where the medium is absent. The observation of jet quenching at RHIC~\cite{Gyulassy:2004zy, Wang:2004dn} and later LHC~\cite{Muller:2012zq, Jacobs:2004qv} provided direct evidence for the creation of QGP medium in heavy ion collisions~\cite{Cao:2020wlm}.\\
The energy loss of partons through medium interaction can often be investigated through the modification of the jet fragmentation functions that govern the production of final state hadrons. In literature, there exist several theoretical approaches to studying energy loss mechanisms. Some of them are GLV model~\cite{Gyulassy:1999zd, Gyulassy:2000fs}, higher twist framework~\cite{Guo:2000nz, Wang:2001ifa}, BDMPS~\cite{Baier:2000mf, dEnterria:2009xfs}, AMY~\cite{Arnold:2002ja}, etc~\cite{Cao:2020wlm, Connors:2017ptx}. The GLV model~\cite{Gyulassy:1999zd, Gyulassy:2000fs}, under the assumption of the thin medium, considers the parton mean free path to be much larger than the colour screening length with nearly static scattering centers in the medium and the interactions with the medium are calculated order by order in opacity, i.e., the ratio of the target thickness to the mean free path. The higher twist framework~\cite{Guo:2000nz, Wang:2001ifa} describes the multiple parton scattering at a medium-modified fragmentation function (FF) obtained by incorporating higher twist corrections to the differential cross-sections in a deeply inelastic e+A scattering (DIS). These corrections are enhanced by the length of the medium and suppressed by the power of the hard scale $Q^2$. In the BDMPS~\cite{Baier:2000mf, dEnterria:2009xfs} approach, the energy loss is calculated using multiple soft scattering approximations obtained by a path integral over the fields in a longitudinally expanding thick medium. AMY~\cite{Arnold:2002ja} formalism employs a hard thermal loop improved pQCD for the scattering and gluon radiation rate calculations in a weakly coupled thermally equilibrated  QGP medium at finite temperature. The radiation rates are solved numerically considering quarks and gluons as (hard) quasi-particles with momenta much larger than medium temperatures. The medium-modified fragmentation functions are obtained by convoluting the vacuum fragmentation function with medium exiting hard parton distribution to calculate final state differential hadronic cross-sections.\\
To perform systematic studies of jets and jet quenching, the theoretical approaches are implemented in Monte-Carlo event generators that incorporate realistic modeling of the geometry of the plasma and its hydrodynamic evolution. Monte-Carlo CUJET~\cite{Buzzatti:2012pe}is the implementation of the GLV model. Likewise, the BDMPS~\cite{Zapp:2012ak} model is implemented in JEWEL~\cite{Zapp:2012ak, Wang:2006qr}, YAJEM~\cite{Perez-Ramos:2014fop}, and Q-PYTHIA~\cite{Armesto:2009fj, Connors:2017ptx}. Similarly, MARTINI~\cite{Schenke:2009gb} and LBT~\cite{Wang:2013cia} are the MC implementation of BDMPS/AMY model and higher-twist formalism~\cite{JETSCAPE:2017eso}. In recent years, a few models have been developed to study about jets and jet quenching using coupled event generators. JETSCAPE model~\cite{JETSCAPE:2017eso} is one of them which utilizes three event generators: linear Boltzmann transport (LBT), modular all-twist transverse-scattering elastic-drag and radiation (MATTER), and modular algorithm for relativistic treatment of heavy-ion interactions (MARTINI). These generators use different sets of assumptions regarding the energy and virtuality of the partons within a jet.\\
The jet observables can be studied by analyzing the signal particle spectra at intermediate to high momenta. The nuclear modification factor $R_{AA}$ is used to quantify the modification to the hadron spectra in nucleus-nucleus collisions as well as find a difference between $p_{T}$-spectra of nucleus-nucleus and p+p collisions~\cite{STAR:2007cqw}. It is defined as the ratio of the particle yield in nucleus-nucleus collisions, scaled by the  average number of binary collisions $N_{coll}$, to the particle yield in pp collisions :
  \begin{equation}\label{eqn1}
R_{AA}(p_{T}) = {\frac{1}{\left\langle N_{coll} \right\rangle}} {\frac{d^{2}N^{AA}/dp_{T}dy} {d^{2}N^{pp}/dp_{T}dy}}
\end{equation}
where, $y$ is the rapidity, $p_{T}$ is transverse momentum, $\left\langle N_{coll}\right\rangle$ is the mean number of binary nucleus-nucleus collisions at a given impact parameters, $N^{AA}$ and $N^{pp}$ are the yield in A+A and p+p collisions. $R_{CP}$ is an alternative to $R_{AA}$, where instead of p+p collisions as a reference, peripheral heavy-ion collisions are used and it is defined as:
\begin{equation}\label{eqn2}
R_{CP}(p_{T}) = {\frac{[{d^{2}N^{AA}/dp_{T}dy}] / { < N_{bin}^{ cent} >}}{[{d^{2}N^{AA}/dp_{T}dy}] / { <N_{bin}^{peri} >}}}.
\end{equation}
$R_{AA}$ usually focuses on intermediate to high $p_T$ regions because the physical processes, such as hadronization, are not calculable using pQCD at low-$p_T$~\cite{Connors:2017ptx}. But in the case of multistrange hadrons, radial flow effects play a significant role in $R_{AA}$ distribution shape at low $p_{T}$ in RHIC energies due to partonic collectivity in heavier strange particles~\cite{STAR:2007cqw}. However, the nucleus effects that could be present in $R_{CP}$ cancel in the ratio but the presence of QGP effects in peripheral collisions can make the interpretation difficult~\cite{Connors:2017ptx}.\\
In this article, we have investigated the nuclear modification factors of (multi-) strange hadrons produced in Au+Au collisions at $\sqrt{S_{NN}}$= 200 GeV using HYDJET++ model. Primarily, we have shown $p_T$-distribution, mean $p_T$, $R_{AA}$ and $R_{CP}$ of (multi-) strange hadrons obtained from HYDJET++ model. The rest of the paper is organized as follows: Section \ref{model} provides a brief description of HYDJET++ model~\cite{Lokhtin:2017rvj, Lokhtin:2005px, Lokhtin:2008xi}. In section \ref{Results}, the obtained results are discussed under various subsections. Finally, we summarize the results in section \ref{conclusion}.  

\begin{figure*}[htbp]

\includegraphics[width=1.0\textwidth] {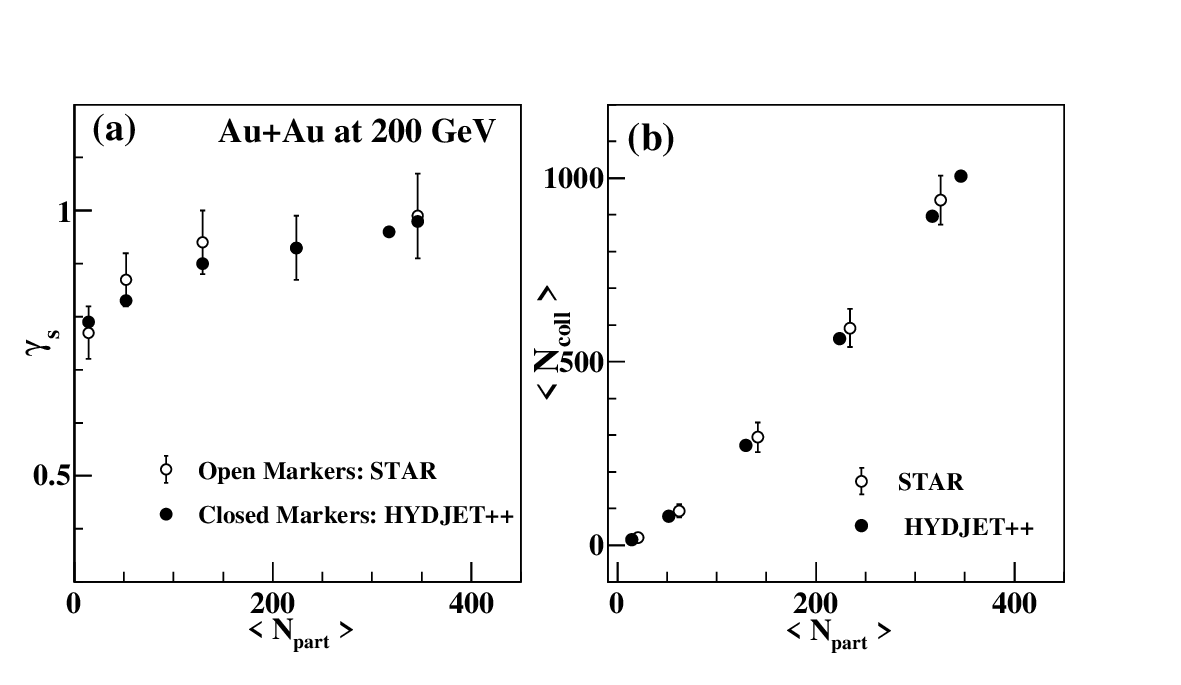}
\caption{(a) $\gamma_{s}$ , and (b) $N_{coll}$ as a function of $N_{part}$. Different open and solid markers show STAR~\cite{STAR:2011fbd, STAR:2006egk, STAR:2010yyv} Collaboration data \cite{STAR:2006uve}, and HYDJET++model results.}\label{fig1}
\end{figure*}


\section{ Physics frameworks of the HYDJET++ Model}
\label{model}
HYDJET++ model is a Monte Carlo event generator that simulates relativistic heavy-ion collisions on an event-by-event basis \cite{Lokhtin:2005px, Lokhtin:2012re}. It is mainly made up of two independent components that simulate soft (low-$p_{T}$ physics) and hard processes (high-$p_{T}$ physics) simultaneously \cite{Lokhtin:2005px}. The soft part of the model is described as a thermal hadronic state that is generated using the parameterization of relativistic hydrodynamics with predefined chemical and thermal freezeout hypersurfaces using the FASTMC generator~\cite{Amelin:2006qe, Amelin:2007ic}. \\
The hard part of the event includes the generation of multi-jets according to the binomial distribution obtained from PYthia QUENched (PYQUEN) energy loss model~\cite{Lokhtin:2014vda}. The PYQUEN model includes the generation of initial parton spectra using PYTHIA~\cite{Sjostrand:2006za} and impact parameter-dependent jet production vertices obtained using realistic nuclear geometry. Further, the path-dependent rescattering of partons is simulated in the medium along with their radiative and collisional energy loss~\cite {Lokhtin:2014vda}. The collisional energy loss of parton per unit length $dE^{coll}/dl$ due to elastic scattering is treated only in high momentum transfer limit and represents the incoherent sum over all scatterings~\cite{Lokhtin:2008xi, Lokhtin:2005px}. The radiative energy loss per unit length $dE^{rad}/dl$  is calculated by BDMS framework~\cite{Lokhtin:2008xi, Baier:1999ds}, where the strength of multiple scattering is characterized by the transport coefficients $\hat{q}$ which is regulated mainly by the initial QGP temperature $T_{0}$ and involves the calculation of the energy spectrum of coherent medium-induced gluon radiation. The final hadronization of hard partons and in-medium emitted gluons according to the Lund string model takes place. The number of jets produced in HYDJET++ is directly related to the number of binary NN collisions at a given impact parameter and the integral cross-section of the hard process in NN collisions with the minimum transverse momentum transfer $p_{T}^{min}$.\\
In this article, our focus is on the analysis of (multi-) strange hadrons production from soft as well as hard parts. We have tuned few of the input parameters of the HYDJET++ model to properly describe the (multi-) strange hadron production. For the present study, chemical freezeout $T_{ch}$ is set to 161.5 MeV~\cite{Cleymans:2004pp}, and thermal freezeout $T_{th}$ is set to 110 MeV. The maximal longitudinal flow rapidity and transverse flow rapidity, i.e. $Y_L^{max}$ and $Y_{T}^{max}$ varied centrality-wise. $Y_L^{max}$ varies from 3.3 to 3.1, and $Y_{T}^{max}$ varies from 0.99 to 0.955 going central to peripheral collisions. $p_T^{min}$ is set to 3.48 GeV/c. In default HYDJET++, the values of the inputs are set to $T_{ch}$=165, $T_{th}$=100 Mev, $Y_L^{max}$=3.3, $Y_T^{max}$=1.1, and $p_T^{min}$=3.55 for Au+Au collisions at  $\sqrt{s_{NN}}$ = 200 GeV. The parameters are tuned in such way so that the non-strange hadron spectra remain unchanged~\cite{ Lokhtin:2016xnl, Lokhtin:2015dka}.
In addition, we have also tuned centrality-dependent strangeness suppression factor $(\gamma_{s})$ to account for the possible non-equilibrium of strange quark in achieving chemical equilibrium~\cite{Singh:2023bzm, STAR:2006egk, Waqas:2021bsy}. These parameters predominantly describe the soft particle production in the model and are tuned to properly describe the production of strange baryons for the present study~\cite{Waqas:2021bsy, Waqas:2021rmb, STAR:2021twy, Bashir:2015jza}. 

  \begin{figure*}[htbp]
\includegraphics[width=1.06\textwidth] {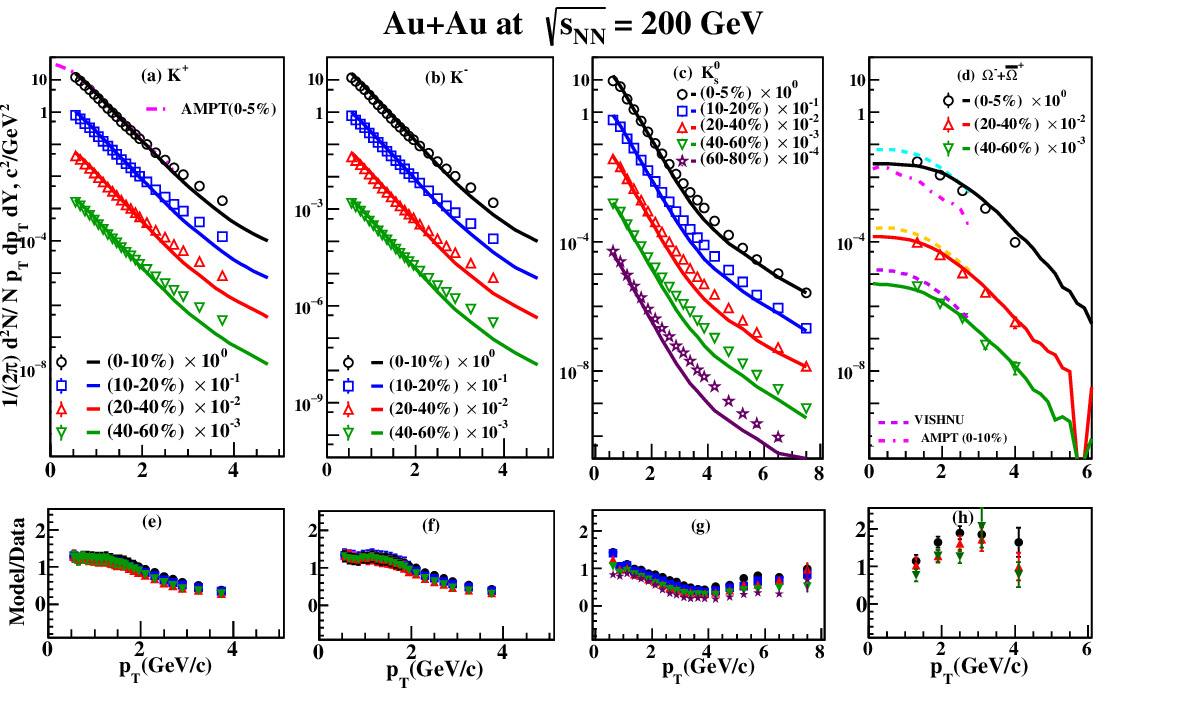}
\caption{Transverse momentum ($p_{T}$) spectra of (a) $K^{+}$, (b) $K^{-}$, (c) $K_{s}^{0}$, (d) $\Omega^{-}+\overline{\Omega}^{+}$ in Au+Au collisons at $\sqrt{s_{NN}}$ = 200 GeV. Different open markers show STAR experimental data for $K_{s}^{0}$, and $\Omega^{-}+\overline{\Omega}^{+}$~\cite{STAR:2011fbd, STAR:2006egk,Zhu:2016qiv,He:2017tla}, PHENIX experimental data for $K^{+}$($K^{-}$) ~\cite{PHENIX:2013kod} . The different lines represent HYDJET++, AMPT, and VISHNU model~\cite{Zhu:2016qiv,He:2017tla} results.}\label{fig2}
\end{figure*}

\begin{figure*}[htbp]
\includegraphics[width=1.06\textwidth] {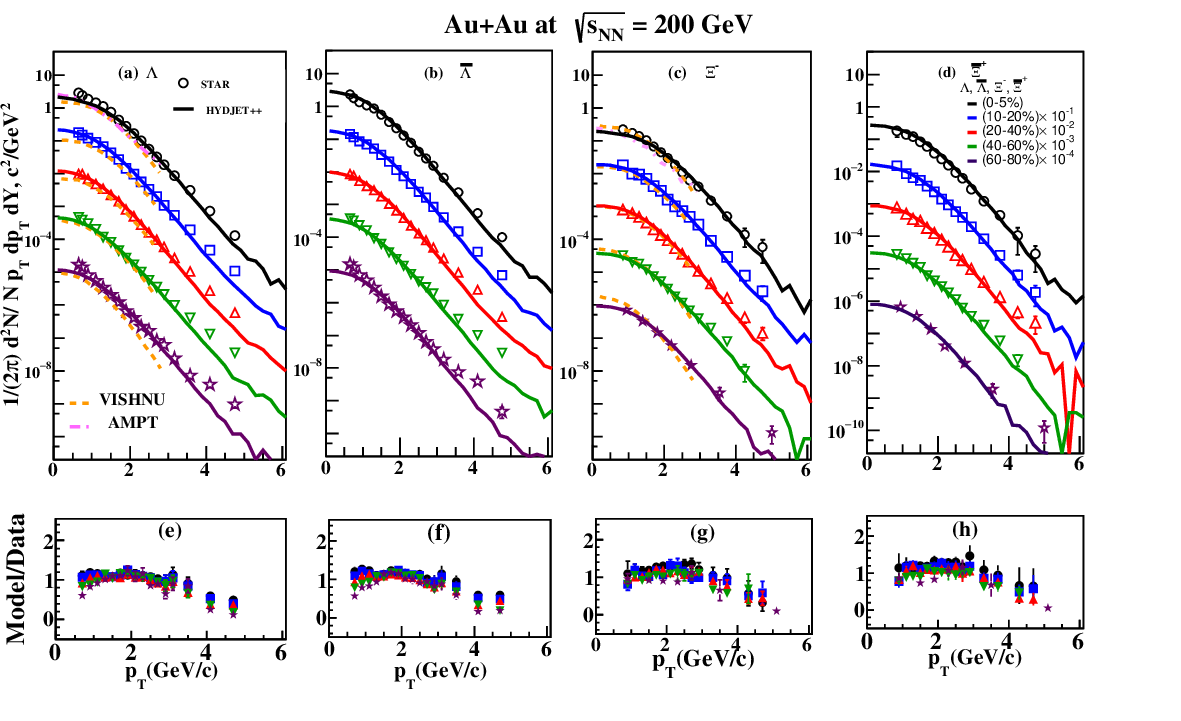}
\caption{Transverse momentum ($p_{T}$) spectra of (a) $\Lambda$, (b) $\overline{\Lambda}$, (c) $\Xi^{-}$, (d) $\overline{\Xi}^{+}$, and model-to-data ratio of corresponding particles in (e), (f), (g), and (h) at $\sqrt{s_{NN}}$ = 200 GeV. Different open markers show STAR experimental data for $\Lambda$($\overline{\Lambda}$), $\Xi^{-}$($\overline{\Xi}^{+}$),~\cite{STAR:2011fbd, STAR:2006egk} . Lines represent HYDJET++, AMPT, and VISHNU model results~\cite{Zhu:2016qiv,He:2017tla} .}\label{fig2.1}
\end{figure*}

\section{Results and Discussions}
\label{Results}


\subsection{$\gamma_{s}$ and $N_{part}$} 
\Cref{fig1}(a) shows the value of $\gamma_{s}$ as a function of $N_{part}$ used in present calculations of HYDJET++ model. We have best fitted the $\gamma_{s}$ input free parameter values for (multi-) strange hadrons with the one reported by STAR experiment~\cite{STAR:2011fbd, STAR:2010yyv, STAR:2006egk} for Au+Au collisions at $\sqrt{s_{NN}}$ = 200 GeV. For non-central collisions, $\gamma_{s}$ shows deviation from unity, and for central collisions $\gamma_{s}$ approaches unity, which suggests equilibration of strange quarks with the increase in system size~\cite{Singh:2023bzm}. $\gamma_{s}$ may also imply a strong comparative enhancement of strange particles from the small volumes of elementary hadron collisions to possible large volumes in nuclear collisions~\cite{Becattini:1997rv}.
In \Cref{fig1}(b), we have shown the variation of $<N_{coll}>$ as a function of $<N_{part}>$ calculated by the HYDJET++ model~\cite{Lokhtin:2008xi} which based on impact parameter b (output parameter $B_{gen}$ and generated in each event between the minimum input parameter ($B_{min}$) and maximum input parameter ($B_{max}$) values) using the differential inelastic AA cross-section obtained from the standard generalization of Glauber multiple scattering model~\cite{Loizides:2017ack}. For comparison, we have also shown the $<N_{coll}>$ and $<N_{part}>$ results used in  STAR experiment~\cite{STAR:2006uve} which is also obtained from MC Glauber model~\cite{Loizides:2017ack}. We find that the HYDJET++ results are in good agreement with experimental data which authenticates the HYDJET++ model for the study of participant and binary scaling. 
 
\subsection{ Transverse momentum spectra $( p_{T} )$ }
\Cref{fig2,fig2.1} shows $p_{T}$-spectra of $K^{+}(K^{-})$, $K_{s}^{0}$, $\Lambda(\overline{\Lambda})$, $\Xi^{-}(\overline{\Xi}^{+})$, and $\Omega^{-}+\overline{\Omega}^{+}$ obtained by HYDJET++ at various centrality intervals. The results are shown within the experimental acceptance region, i.e,  $|y|<$ 0.35 for $K^{+}$($K^{-}$), $|y|<$ 0.5 for  $K_{s}^{0}$, $|y|<$ 1.0 for $\Lambda(\overline{\Lambda})$, $|y|<$ 0.75 for $\Xi^{-}(\overline{\Xi}^{+})$ and $\Omega^{-}+\overline{\Omega}^{+}$. The model results are compared with the experimental data from STAR and PHENIX collaborations~\cite{STAR:2011fbd, STAR:2006egk, Zhu:2016qiv, He:2017tla, PHENIX:2013kod}.
The lower panel of \Cref{fig2,fig2.1} show the model-to-data ratio where we observe that the model describes the $p_{T}$-spectra of $\Lambda(\overline{\Lambda})$ and $\Xi^{-}(\overline{\Xi}^{+})$ baryon up to $p_{T}\approx$ 4 GeV/c and thereafter it underpredicts the experimental data for all the centrality intervals. The model provides a good estimate of the experimental data of $K^{+}(K^{-})$ and $K_{s}^{0}$ at low-$p_{T}$ but also underestimates the experimental data in the intermediate $p_{T}$ region. However, towards high-$p_{T}$ a better agreement is obtained with the experimental data. The observed behaviour is likely due to less production of kaons at the intermediate $p_{T}$ region in the HYDJET++ model.
Finally, for $\Omega$ baryon the model overestimates the experimental data by a large factor of $\sim 2$  at the intermediate $p_{T}$ region.  Thus, from $p_T$ spectra of (multi-) strange hadrons, we observe that the HYDJET++ model does not achieve thermal equilibrium for $\Omega$ baryons in each centrality bin and for kaons, $\Xi$, and $\Lambda$ towards peripheral collisions.\\
The $p_{T}$-spectra obtained by HYDJET++ are also compared with the available AMPT and VISHNU models. AMPT results~\cite{He:2017tla,Lin:2004en,Pal:2001zw} are shown for $K^{+}$,$\Lambda$, and $\Xi^{-}$ at (0-5\%) centrality interval and $\Omega^{-}+\overline{\Omega}^{+}$ at (0-10\%) centrality interval. The VISHNU model results~\cite{Zhu:2016qiv} are shown for $\Lambda$, $\Xi^{-}$, and $\Omega^{-}+\overline{\Omega}^{+}$ at all the centrality intervals under study. AMPT is a microscopic transport model in which spatial and momentum distributions of hard minijet partons and soft excited strings from HIJING~\cite{Gyulassy:1994ew} model as initial conditions~\cite{Lin:2004en}. Zhang's parton model (ZPC)~\cite{Zhang:1997ej} is then used to model scattering among partons which is followed by a hadronization process. In the default AMPT model, partons recombine with their parent strings when their interaction stops, and then the Lund string fragmentation model is used to convert the resulting strings into hadrons. The string melting version is based on the quark coalescence model to convert partons into hadrons. Finally, the scattering among the resulting hadronic matter is described by the ART~\cite{Li:2001xh} hadronic transport model.
The VISHNU ~\cite{Zhu:2016qiv} is a hybrid model that uses VISH2+1 viscous hydrodynamics for describing the expansion of strongly interacting QGP matter and UrQMD~\cite{Lang:2012nqy} model which is a microscopic hadron cascade model for describing the dynamics of the hadronic evolution. The initial conditions for hydrodynamic simulation are provided by a colour glass condensate (CGC) inspired MC-KLN model with fluctuating initial entropy density profiles. \\
From \Cref{fig2,fig2.1}, we observe that the AMPT model provides a good description of $K^{+}$ spectra but underestimates the $\Lambda$ and $\Xi^{-}$ spectra possibly because of the absence of strangeness production and annihilation processes in the present version~\cite{Singh:2023bzm, He:2017tla}.
VISHNU model, on the other hand, underestimates the $\Lambda$ baryon $p_{T}$-spectra, however, it provides a good agreement with the $\Xi^{-}$ baryon $p_{T}$-spectra for all the centrality intervals. The underestimation of $\Lambda$ in VISHNU model is because the calculation of $\Lambda$ only includes strong resonance decays from UrQMD part, while experimental $\Lambda$ spectra are feed-down corrected for multi-strange baryon weak decays only. The overestimation of $\Omega$ spectra is consistent with the centrality-dependent multiplicity difference between model and data.

\begin{figure*}[ht!]
\includegraphics[width=0.6\textwidth] {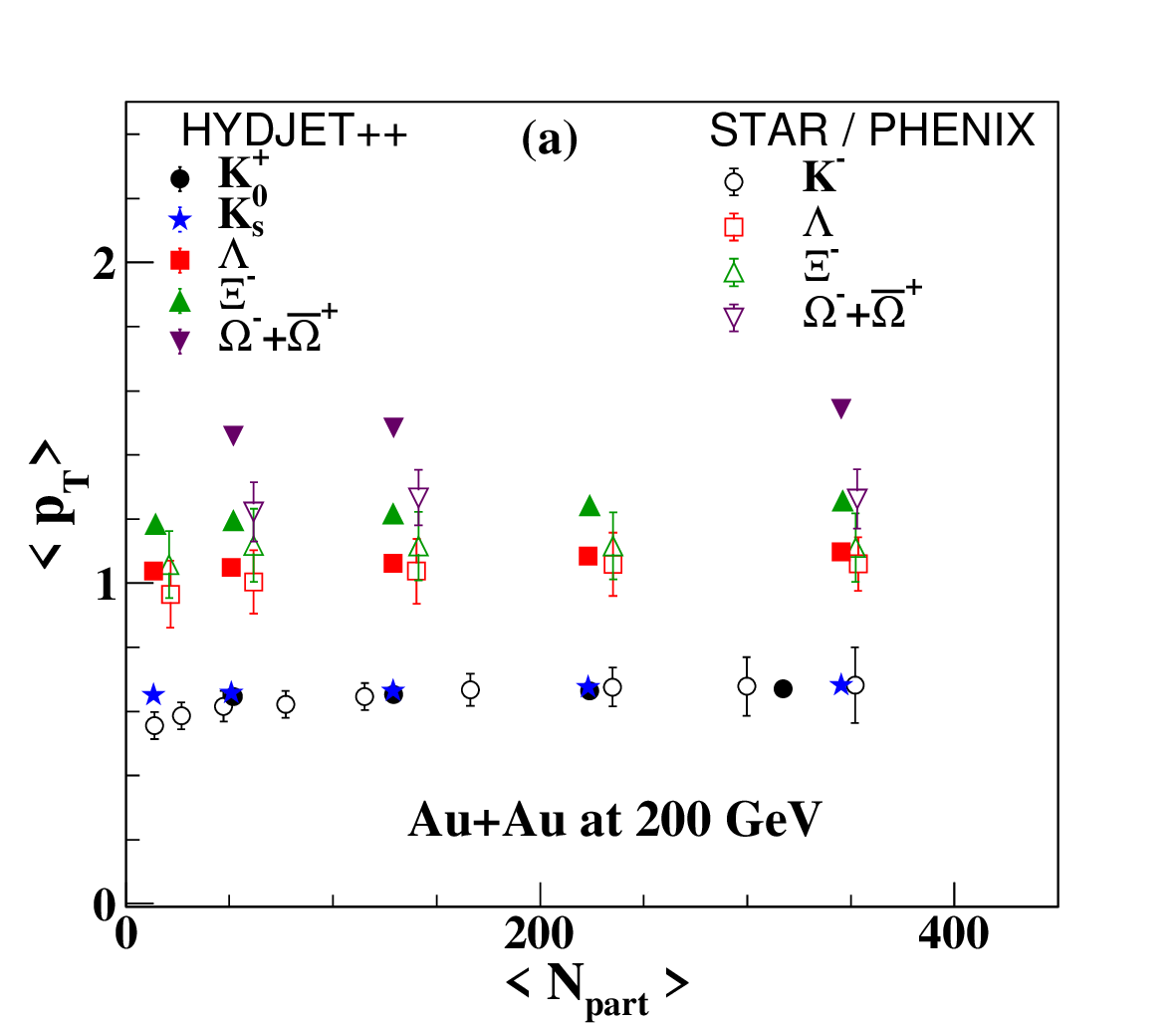}
\caption{ Mean $p_T$ of (multi-) strange hadrons as a function of $N_{part}$  in Au+Au collisons at $\sqrt{s_{NN}}$ = 200 GeV. Different open and solid markers show STAR experiment data for $\Lambda$, $\Xi^{-}$, and $\Omega^{-}+\overline{\Omega}^{+}$~\cite{STAR:2008med,Aichelin:2010ed}, PHENIX experiment data for $K^{-}$~\cite{PHENIX:2003iij, Aichelin:2010ed} and HYDJET++ results.}\label{fig3}
\end{figure*}

\begin{figure*}[htbp]

\includegraphics[width=\textwidth] {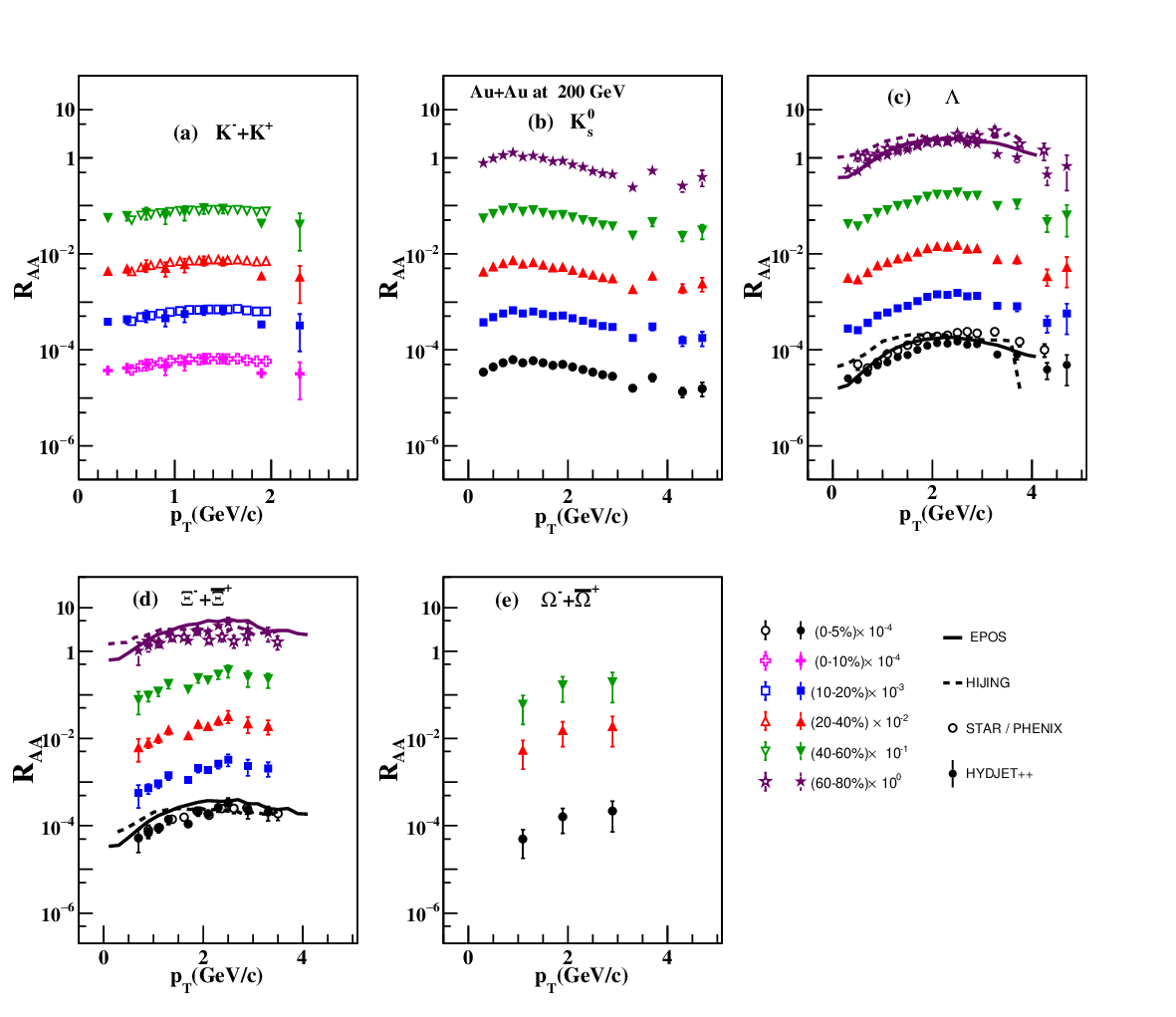}
\caption{$R_{AA}$ of (a) $K^{+}+K^{-}$, (b) $K_{s}^{0}$, (c) $\Lambda$, (d) $\Xi^{-}+\overline{\Xi}^{+}$, (e) $\Omega^{-}+\overline{\Omega}^{+}$ in Au+Au collisons at $\sqrt{s_{NN}}$ = 200 GeV as a function of $p_T$. Different open markers show STAR experiment data for $\Lambda$, $\Xi^{-}+\overline{\Xi}^{+}$ ~\cite{STAR:2011fbd, STAR:2003wqp, STAR:2006egk,STAR:2006nmo, ToporPop:2004lve}, and PHENIX experiment data for $K^{+}+K^{-}$ ~\cite{PHENIX:2013kod}. Solid markers show the HYDJET++ results and different lines represent EPOS and HIJING model results~\cite{STAR:2007cqw}.}\label{fig4}

\end{figure*}

\begin{figure*}[htbp]

\includegraphics[width=\textwidth] {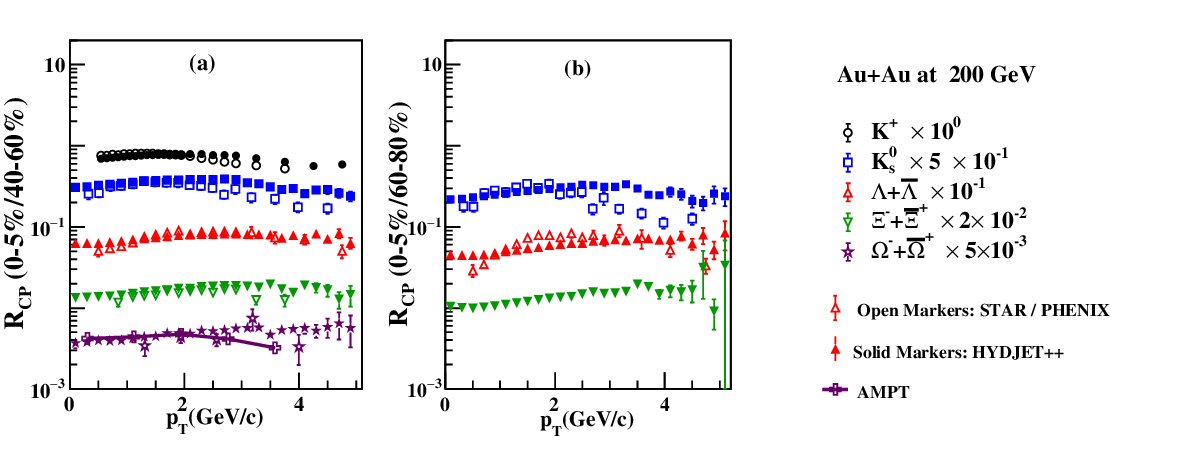}
\caption{ The ratio $R_{CP}$ for $K^{+}$, $K_{s}^{0}$, $\Lambda+\overline{\Lambda}$, $\Xi^{-}+\overline{\Xi}^{+}$, and $\Omega^{-}+\overline{\Omega}^{+}$ as a function of $p_T$ at midrapidity. for $K^{+}$ (0-10\%) to (40-60\%) ratio is shown while for other particles (0-5\%) to (40-60\%) ratio are presented in panel (a). In panel (b), (0-5\%) to (60-80\%) ratio is shown for Au+Au collisions at $\sqrt{s_{NN}}$ = 200 GeV. Different open and solid markers show STAR experiment data for $K_{s}^{0}$,  $\Lambda$, $\Xi^{-}+\overline{\Xi}^{+}$, and $\Omega^{-}+\overline{\Omega}^{+}$~\cite{STAR:2011fbd,STAR:2003wqp, STAR:2006egk,STAR:2006nmo,STAR:2007cqw}, PHENIX experiment data for $K^{+}$~\cite{PHENIX:2013kod}, and HYDJET++ results. The line represents the AMPT model result~\cite{Ye:2017ooc}.}\label{fig5}
\end{figure*}

\begin{figure*}[htbp]

\includegraphics[width=0.8\textwidth] {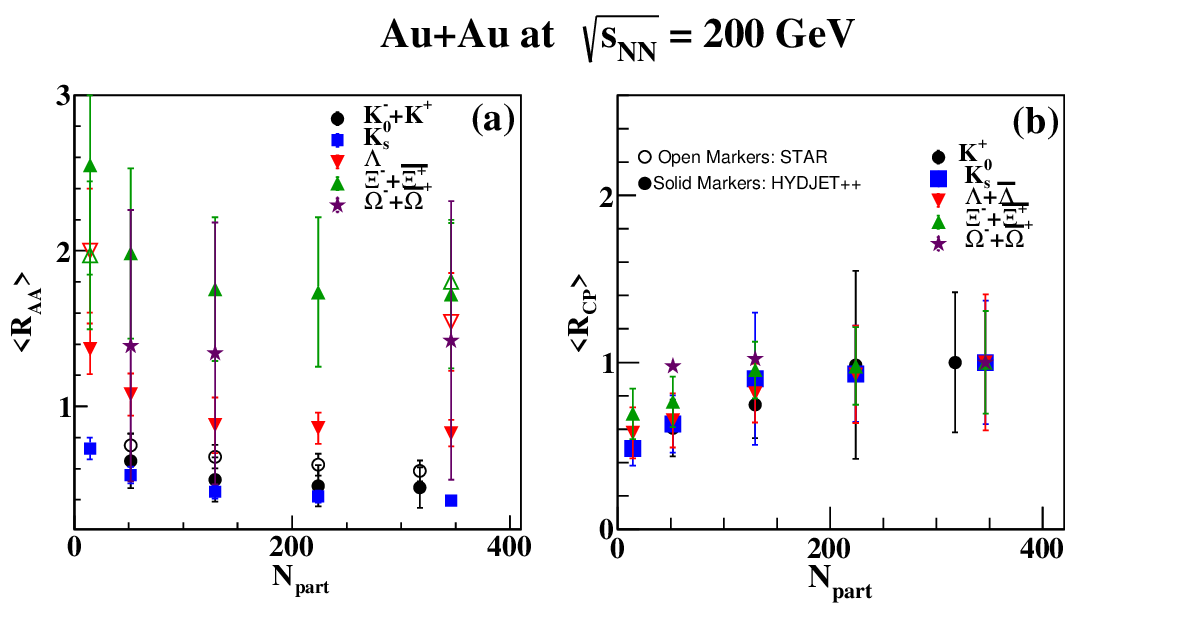}
\caption{(a)  $\left\langle R_{AA}\right\rangle$, and (b) $\left\langle R_{CP}\right\rangle$  of  $K^{+}$, $K_{s}^{0}$, $\Lambda+\overline{\Lambda}$, $\Xi^{-}+\overline{\Xi}^{+}$, and $\Omega^{-}+\overline{\Omega}^{+}$,  $\left\langle R_{CP}\right\rangle$  as a function of $N_{part}$. $\left\langle R_{CP}\right\rangle$ shown as the ratio of most central collisions (0-5\%) to increasing centrality intervals ( 0-5\%, 10-20\%, 20-40\%, ...). The experimental data is taken from STAR~\cite{STAR:2011fbd,STAR:2003wqp, STAR:2006egk,STAR:2006nmo,STAR:2007cqw,Ye:2017ooc} Collaboration.}\label{fig6}

\end{figure*}

\hfill

\subsection{ Mean $p_{T}$ }
 $p_T$-spectra of particles contain information about kinetic freezeout properties and transverse expansion velocity (radial flow). The spectra shape can be quantified by the average transverse momentum $<p_T>$~\cite{STAR:2008med}. In \Cref{fig3}, we have shown the variation of mean $p_{T}$ as a function of $N_{part}$ for different (multi-) strange hadrons.  We have also compared that $<p_{T}>$ obtained from HYDJET++ with the available experimental data from STAR~\cite{STAR:2008med, Aichelin:2010ed}, and  PHENIX~\cite{PHENIX:2003iij} collaborations. We observe that $<p_T>$ of kaons matches well with the experimental data towards central collisions while the model overpredicts the experimental data at peripheral collisions. $<p_T>$ of $\Lambda$ is in good agreement with experimental data for the whole $N_{part}$ range. For $\Xi^{-}$ baryon, the model slightly overpredicts the experimental data, and for $\Omega^{-}+\overline{\Omega}^{+}$ baryon, a large difference between the experimental data and HYDJET++ model result is observed. The overprediction of $<p_T>$ by the HYDJET++ model might indicate that the model fails to achieve
proper radial flow and thermal equilibrium for kaons towards peripheral collisions and for $\Omega^{-}+\overline{\Omega}^{+}$ baryon for all the centrality intervals.~\cite{Singh:2023bzm, Zhu:2015dfa, STAR:2008med}. 

\subsection{ Nuclear modification factors ( $R_{AA}$ and $R_{CP}$)}
\Cref{fig4} shows variation of $R_{AA}$ as a function of $p_{T}$ for (multi-) strange hadrons observed by HYDJET++ in Au+Au collisions at $\sqrt{s_{NN}}$ =200 GeV. In the calculation of $R_{AA}$ from HYDJET++ model, the yield of (multi-) strange hadrons in p+p collisions is taken from the STAR experiment~\cite{STAR:2006nmo} because of the limitation of the HYDJET++ model to simulate p+p or p+A collisions. For the sake of comparison with the experimental findings, the results obtained by the STAR and PHENIX collaborations are also presented. HYDJET++ model results are also compared with the results of EPOS and HIJING models~\cite{STAR:2007cqw}. HIJING is a QCD-inspired model for the production of multiple jets and associated particles in heavy ion collisions. The model includes mini jet production, soft excitation, nuclear shadowing of parton distribution functions, and jet interaction in the QGP medium. The gluon bremsstrahlung induced by soft interaction is modeled using a simple collinear gluon splitting scheme with given energy los $dE/dz$ with the assumption that the interaction only takes place with the locally comoving fluid in the transverse direction~\cite{Gyulassy:1994ew}. EPOS is a parton model ~\cite{STAR:2007cqw} in which heavy ion collisions are described by many binary interactions. A longitudinal colour field expressed as a relativistic string or parton ladder is used to describe each binary interaction. Prior to hadronization, the collision region is divided into the core region with a high density of strings and the corona which has a low string density. The particle production from the corona is modeled using string fragmentation while the production from the core is modeled using a statistical hadronization process with a collective flow profile. However, the EPOS model has evolved with the inclusion of a 3D+1 viscous hydrodynamics approach called VHLLE for the evolution of bulk matter, the interaction between bulk matter and quenched jets, cooper-frye description for determining particle spectra at freezeout, and UrQMD based hadronic afterburners for final state hadronic interactions~\cite{Kincses:2022eqq, Werner:2012sv, Werner:2012xh, Pierog:2013ria}. $R_{AA}$ results from HYDJET++ model calculations are not shown at high $p_{T}$ because of the unavailability of the invariant yield of (multi-) strange hadrons at high $p_T$ in p+p collisions from STAR experiment~\cite{STAR:2006nmo}.
Nonetheless, HYDJET++ calculations follow a similar trend as observed in experimental results. The suppression is more in central collisions than the peripheral collisions which is possible because of the smaller overlap region towards peripheral nucleus-nucleus collisions resulting in a lower energy density and temperatures towards peripheral collisions than central ones.\\
From \Cref{fig4}(a), we observed that HYDJET++ reproduced the $R_{AA}$ for kaons quite successfully over the whole $p_{T}$ range for all the centrality intervals. In \Cref{fig4}(c), we observed that the HYDJET++ model underestimates the $R_{AA}$ for $\Lambda$ in (0-5\%) centrality interval and approximately reproduces the experimental data in (60-80\%) centrality interval. HIJING model~\cite{ToporPop:2004lve,ToporPop:2007hb} overestimates the experimental data in both the centrality intervals indicating that multi-strange hadrons are produced early in the collisions and could be explained as an effect of fluctuations of the transient strong color field at early time. Only EPOS~\cite{Werner:2007bf, Werner:2006dx} convincingly reproduces the experimentally observed $R_{AA}$ in both the centralities for $\Lambda$ baryon. From \Cref{fig4} (d), we observe that the HYDJET++ model reproduces the experimental data of $\Xi$ baryon in (0-5\%) centrality interval and slightly overestimates the experimental in (60-80\%) centrality interval. However, both HIJING and EPOS models overestimate the experimental data for $\Xi$ baryon at both the centrality intervals. The experimental data for $K_{s}^{0}$ and $\Omega$ along with some centrality intervals for $\Lambda$ and $\Xi$ is currently unavailable. Therefore, only HYDJET++ results are shown. \\
 \Cref{fig5} represents the variation of $R_{CP}$ as function of $p_{T}$ obtained using HYDJET++ model in Au+Au collisions at  $\sqrt{s_{NN}}$ =200 GeV for (multi-) strange hadrons. \Cref{fig5}(a) shows $R_{CP}$ as (0-10\%) to (40-60\%) ratio for $K^{+}$, (0-5\%) to (40-60\%) ratio for $K_{s}^{0}$, $\Lambda$, $\Xi$, and $\Omega$ while \Cref{fig5}(b) shows $R_{CP}$ as (0-5\%) to (60-80\%) ratio for $K_{s}^{0}$, $\Lambda$, and $\Xi$.
 From \Cref{fig5}(a), we observe that HYDJET++ model describes the experimental data for $K^{+}$ and $K_{s}^{0}$ up to $p_{T}\approx$ 2 GeV/c beyond which it overestimates the data. For $\Lambda$ baryon, HYDJET++ results for $R_{CP}$ match well with the experimental data. For $\Xi$ baryon, HYDJET++ qualitatively describes the experimental data but quantitively it slightly overestimates the experimental data. Because of less number of experimental data points and large statistical errors, the exact behaviour for $R_{CP}$ of $\Omega$ baryon is unknown, however, both HYDJET++ and AMPT models~\cite{Ye:2017ooc} nearly scale with experimental data. In intermediate $p_T$ regions, at top RHIC energies, the quark coalescence mechanism during hadronization plays a significant role in describing the shape of $R_{CP}$ spectra along with parton energy loss in the dense medium~\cite{STAR:2007cqw}. The absence of quark coalescence in the HYDJET++ model is the possible reason for the overestimation of $R_{CP}$ spectra of (multi-) strange hadrons in the intermediate $p_T$ region.\\ 
The inconsistency of the HYDJET++ model in describing the $R_{CP}$ spectra at intermediate $p_T$ can be improved by incorporating mini jet production~\cite{Bravina:2020sbz} and/or implementing the interactions between jet partons and in-medium emitted partons~\cite{Singh:2023bzm}.\\
\Cref{fig6}(a) shows the variation of $p_{T}$ integrated $R_{AA}$ as a function of $N_{part}$ at midrapidity for (multi-) strange hadrons obtained by HYDJET++ in Au+Au collisions at $\sqrt{s_{NN}}$= 200 GeV. We observe that $<R_{AA}>$ of $K^{+}+K^{-}$, $K_{s}^{0}$, $\Lambda$, and $\Xi^{-}+\overline{\Xi}^{+}$ decreases with increasing $<N_{part}>$ except for $\Omega^{-}+\overline{\Omega}^{+}$ which is almost independent of $N_{part}$. The $<R_{AA}>$ increases with increasing valence (anti-) strange quark content showing the mass ordering effect related to radial flow. However, the observed $<R_{AA}>$ of $\Omega^{-}+\overline{\Omega}^{+}$ is smaller than $\Xi^{-}+\overline{\Xi}^{+}$. We also observe that the $<R_{AA}>$ of 
$\Xi^{-}+\overline{\Xi}^{+}$ and $\Omega^{-}+\overline{\Omega}^{+}$ is greater than 1. This is because the integrated yield is mainly dominated by low-$p_T$ particles and heavier particles show an enhancement at low-$p_T$. On comparing the observed $R_{AA}$ with the STAR experiment~\cite{ STAR:2011fbd, STAR:2003wqp, STAR:2006egk, STAR:2006nmo, STAR:2007cqw}, we observe that HYDJET++ slightly underpredicts the experiment data of $R_{AA}$ for kaons. However, there is a large difference between the $<R_{AA}>$ of HYDJET++ and experimental data for $\Lambda$ and $\Xi^{-}+\overline{\Xi}^{+}$.\\
Similarly, \Cref{fig6}(b) shows the variation of $p_{T}$ integrated $R_{CP}$ as a function of $N_{part}$. The $<R_{CP}>$ is calculated as the ratio of most central collisions($0-5\%$) to increasing centrality intervals(0-5\%, 10-20\%, 20-40\%,..). We observe that $<R_{CP}>$ increases with increasing $N_{part}$ for all the strange hadrons except for $\Omega^{-}+\overline{\Omega}^{+}$ which shows a decrease with increasing $N_{part}$. It may be because of the overestimation of $p_T$-spectra of $\Omega$ baryon for all the centrality intervals by the HYDJET++ model. For $\Omega^{-}+\overline{\Omega}^{+}$, $<R_{CP}>$ is greater than 1 for ($0-5\%$ to $20-40\%$) ratio and less than 1 for $(0-5\%$ to $ 40-60\%)$ ratio while for other particles $<R_{CP}>$ is less than 1 for central to peripheral ratio and it approaches unity towards central collisions. Looking at central to peripheral ratios towards peripheral collisions, we observe a particle type dependence i.e., heavier particles are less suppressed than lighter particles.\\

\section{Conclusion}
\label{conclusion}
We have studied the suppression of (multi-) strange hadrons in Au+Au collisions at $\sqrt{s_{NN}}$ = 200 GeV using the HYDJET++ model. We have shown the $p_{T}$-spectra of $K^{+}(K^{-})$, $K_{s}^{0}$, $\Lambda((\overline{\Lambda}$), $\Xi^{-}(\overline{\Xi}^{+})$, and  $\Omega^{-}+\overline{\Omega}^{+}$ hadrons in various centrality intervals. We observed that the model provides a good description of $p_{T}$-spectra of (multi-) strange hadrons in central and semi-central collisions. For peripheral collisions, the model underpredicts the yield of $K$, $\Lambda$, and $\Xi$ hadrons towards high-$p_{T}$. We have shown the $<p_{T}>$ results obtained by the model for (multi-) strange hadrons and observed that the model fails to achieve thermal equilibrium for $\Omega$ baryon in each centrality interval and in peripheral collisions for kaons The nuclear modification factors ( $R_{AA}$ and $R_{CP}$) for (multi-) strange hadrons such as kaon, $K_s^{0}$, $\Lambda$ and $\Xi$ are well described by the model in low-$p_{T}$ regions. However, towards high-$p_{T}$ regions, the model slightly underpredicts the experimental data of $R_{AA}$ due to the absence of a quark coalescence mechanism. We also observed that the suppression is higher in the central collisions which is in agreement with the experimental results. Using this model we analyze lighter strange/heavier strange hadrons anomaly, the particle species dependence, centrality dependence in Au+Au collisions, as well as the differences in nuclear modification factors $R_{AA}$ (that relate Au+Au and p+p collisions) and $R_{CP}$ (comparing central and peripheral collisions).\\
Thus, the present study has highlighted the effect of the jet-quenching phenomenon on the production of strange and multi-strange hadrons. However, improving the strangeness production towards high-$p_{T}$ region in peripheral collisions might aid the model to put strong constraints on jet-quenching phenomena. Further, the results obtained in the present work motivate us to study the production of pure strange hadrons, $\phi$ and $\Omega$ as well as heavy quark production by retuning the strangeness suppression factor ($\gamma_s$) and charmness suppression factor ($\gamma_c$) at RHIC and LHC energies from HYDJET++ model.

\section{Acknowledgements}

 BKS gratefully acknowledges the financial support provided by the BHU Institutions of Eminence (IoE) Grant No. 6031, Govt. of India. AS would like to thank CSIR, India for providing a Senior Research Fellowship. GD acknowledges the financial support obtained from UGC under the research fellowship scheme in central universities.
 
\section{Data Availability Statement}
The data used to support the findings of this study are included within the article and are cited at relevant places within the text as references. Our finding results will be made available upon request to the corresponding author.

\end{document}